# Optically induced charge transfer in a topological insulator observed with 10.8 eV time-resolved photoemission spectroscopy

Ruslan Chulkov[1], Vishal Shokeen[1], Alexander Yaroslavtsev[2], Simone Laterza[3], Erik. V. Janetta[1], Frederico Cilento[3], Fulvio Parmigiani[3], Hermann A. Dürr[1*]

[1] Department of Physics and Astronomy, Uppsala University, Box 516, 75120 Uppsala, Sweden
[2] Science division, MAX IV, Lund University, Fotongatan 2, Lund, Sweden
[3] Elettra– Sincrotrone Trieste S.C.p.A., Strada Statale 14, km 163.5, Trieste, Italy

*Corresponding author, email: hermann.durr@physics.uu.se

ABSTRACT:

We combine time-of-flight photoelectron detection with 10.8 eV probe pulses of high repetition rate, energy resolution, and time resolution. This enables time- and angle-resolved photoelectron spectroscopy (TR-ARPES) experiments over a large electron momentum region for investigating electron dynamics in complex materials. With this tool, we study the optically induced electron dynamics of the $Bi_2Se_3$ topological surface state and find that on the fs to ps timescale it is dominated by electronic charge transfer processes between bulk and surface states.

# I. INTRODUCTION

Angle-resolved photoemission spectroscopy (ARPES) directly accesses electronic band structures and electronic self-energies with momentum-resolution. The dramatically improved ARPES energy resolution down to meV scales enabled access to low-energy excitations in quantum materials ranging from two-dimensional quantum materials [1-5] over high Tc superconductors [6-9] to topological materials [10, 11]. While the above developments are enabled through the access to narrow bandwidth continuous lasers and synchrotron light sources, the development of pulsed fs optical lasers and x-ray free electron lasers enabled the extension of ARPES into the time domain, with direct access to the dynamics of electronic order parameters [12, 13].

In ARPES experiments, the binding energy $E_B$ and the parallel momentum $\hbar k_{||}$ of electrons inside materials can be determined by the energy and momentum conservation laws of the photoemission process, once the electron's kinetic energy $E$ and emission angle $\theta$ have been measured by an electron analyzer

$$E = h\nu - W - E_B \tag{1}$$

$$k_{||} = 1/h \sqrt{2mE} \sin \theta \tag{2}$$

where m is the free electron mass, $h\nu$ is the incident photon energy and $W$ is the sample workfunction [14]. Eqs. (1) and (2) shows that higher photon energies result in larger photoelectron kinetic energies, leading to a broader coverage of the momentum space. However, as photon energy increases, momentum resolution decreases [15]. In this regard, a photon energy on the order of 11 eV is a good compromise for accessing a relatively broad k-space region while achieving high momentum resolution [15, 16]. Motivated by this, significant efforts have been directed to develop femtosecond laser-based photon sources for ARPES, which provide high time and energy resolution [17-22].

Here we describe our setup that comprises a 10.8 eV photon source generating narrow bandwidth (10-20 meV) pulses with a 460 ± 20 fs pulse duration to study electronic structure changes with time-resolved time-of-flight electron energy detection over a $30^{o}$ 2D emission angle. We apply this new instrument to study the electron dynamics at the surface of the prototypical topological insulator $Bi_2Se_3$ that attracted many time-resolved ARPES studies [23-30]. We show that the dynamics following 1.5 eV optical excitation is strongly influenced by fs electron transfer processes between bulk and topological surface states followed on the ps timescale by a back transfer of electrons. We find that during these transfer processes, the electron distribution deviates from the equilibrium Fermi-Dirac distribution.

## II. EXPERIMENT

The experimental setup is illustrated in Fig. 1(A). It utilizes a 10.8 eV photon generation scheme similar to that described previously [17, 18], with one notable difference being a nearly collinear incidence of pump and probe laser beams onto a sample, thus, improving time resolution compared to ref. [17]. The setup includes a master laser (CARBIDE-CB3, Light Conversion) which operates at the pulse repetition rate of 120 kHz and generates femtosecond pulses with a full width at half the maximum (FWHM) duration of 190 fs at the fundamental harmonics (the photon energy of ≈1.2 eV).

A fraction of the fundamental harmonics beam is used to pump an optical parametric amplifier (ORPHEUS-ONE-HP OPA, Light Conversion) which delivers the pump beam for the ARPES experiment. A pulse picker at the OPA input allows the pump and probe pulse pattern to be different. The main output port of the OPA provides continuous spectral tunability in the range of 0.08 – 0.92 eV. Alternatively, we can use an output port of the intermediate OPA stage, which delivers photons in the range of 1.46 – 1.83 eV.

The probe photons for the ARPES experiment are obtained via cascade harmonics generation and frequency mixing [17, 31]. For this, another fraction of the fundamental harmonics beam is first down collimated to ~3.5 mm by using a reflecting telescope and frequency doubled in a 2.5 mm thick beta barium borate (BBO) crystal with an efficiency of ~50%. The crystal cut ($\varphi=90^{o}$, $\theta=23.4^{o}$) is designed for the Type-I phase-matched second harmonics generation (SHG), with a group delay between the harmonics that has been numerically estimated to be ~150 fs. This delay can be effectively compensated in the second BBO crystal which is used for the $3^{rd}$ harmonic generation (THG) by mixing the fundamental and $2^{nd}$ harmonics beams with Type-II phase matching. More specifically, the 2-mm thick crystal cut with $\varphi=0^{o}$, $\theta=62.8^{o}$ provides a negative group delay equal to -140 fs. Despite a weaker nonlinearity of BBO at such an interaction type as compared to that at Type I, light intensity at the femtosecond time scale makes it possible to routinely achieve up to 10% conversion efficiency for the $3^{rd}$ harmonic without the need for additional delay compensators. Both the BBO crystals are put into ovens and thermally stabilized at 70 $^{o}$C. Heating the crystals helps to mitigate the color center formation effect and ensures long-term stability of the harmonic generation with a relative power variation of better than 0.3% (RMS).

The 10.8 eV probe photons are generated by tripling the frequency of the spectrally purified $3^{rd}$ harmonics in a 230 mm long gas cell filled with xenon [32-34]. The 10.8 eV output is refocused and directed to the sample with the help of spherical (RM) and cylindrical mirrors (TM1). Both the mirrors have a dichroic dielectric coatings (Layertec GmbH) that enables the $3^{rd}$ harmonics intensity to be efficiently suppressed. Additionally, the probe and $3^{rd}$ harmonics beams are spatially separated by the second lithium fluoride wedged window of 5° at the gas cell exit (LF1), which acts as a dispersive element for the third harmonic and the probe beam. The transmission for fresh optics at 10.8 eV is estimated to be 16%. The optical elements for the probe beam are mounted in a rough-vacuum chamber which is continuously purged by pure argon at a pressure of ≈1 mbar during operation. This mitigates degradation of the optical elements due to laser-assisted carbon contamination [35-38]. The optics chamber is isolated from the ultra-high-vacuum ARPES chamber by a viewport with a 2 mm thick plane-parallel lithium fluoride window (LF2).

After passing the optical delay line, the pump laser beam enters the recombination chamber via a ≈2.5x beam expander (BE) and is then directed to the ARPES chamber through the same LF2 viewport, with $1.5^{o}$ angle relative to the probe beam. This nearly collinear pump-probe geometry avoids temporal broadening of the pulse cross-correlation trace due to the the spatially varying time delay across the pump/probe focal spots on the sample ($26^{o}$ incidence angle) of 520x250 $\mu m^2$ and 220x180 $\mu m^2$ (FWHM), respectively (see Figs. 1B, C). The spot sizes were measured by replacing the sample with a Ce:YAG screen. In this geometry, circular pump/probe beams will become ellipical on the sample due to the grazing incidence. This can be counteracted in the optics chamber by introducing astigmatism into the beams. Astigmatism in introduced to the probe beam by the spherical refocussing mirror RM together with the cylindrical mirror TM1 in such a way that the probe spot is nearly circular at grazing incidence on the sample. This can also be done in future modifications for the pump spot.

Photoelectrons are detected by an ARTOF 2 time-of-flight analyzer (Scienta Omicron AB) which consists of a multi-element electrostatic lens system, a stack of two multichannel plates (MCP), and a delay line detector [39]. In the angular resolved operation mode [39], which is used for this publication, the arrival time and detection position of a photoemitted electron are processed to determine its kinetic energy and coordinates in the momentum space. Such a three-dimensional band structure mapping does not require mechanical rotation of the sample that significantly simplifies the sample holder design. Moreover, because the electrons are collected over a large solid angle, this promotes an efficient electron acquisition with a low background noise that is particularly useful for weak excited-state populations and momentum-dependent relaxation.

All ARPES measurements shown here were obtained by a $3^{rd}$ harmonics radiation beam energy of about 0.4 µJ beam energy, as described it in refs. [17, 31]. The gass pressure was adjusted to the maximum ARPES count rate as shown in Fig. 1D. Under this condition, the typical count rates of the photoemitted electrons did not exceed 30 kHz, which, at the laser repetition rate of 120 kHz ensures less than one electron on average per pulse. In section IIIA we demonstrate that at such probe intensities space charge effect during ARPES measurements are avoided.

A single crystal of $Bi_2Se_3$ (>99.995% purity, $4.5 \times 3.5 \times 0.5$ $mm^3$ dimensions) is provided by HQ Graphene. A fresh crystal surface is prepared in a load-lock chamber at $\sim 10^{-8}$ mbar by in-situ cleaving the sample with the help of an adhesive tape, just before transfereing the sample into the ARPES chamber. Time resolved ARPES measurements were performed under ultrahigh-vacuum conditions (pressure $<2 \times 10^{-10}$ mbar) at the optical pump fluence of $\sim 0.2$ $mJ/cm^2$. In order to compare with literature measurements [17, 18, 20, 24, 40-44], the pump photon energy was set to 1.5 eV with a 120 fs FWHM pulse duration. All measurements in this paper were performed at room temperature.

The temporal resolution of the setup has been determined by looking at the evolution of the time-resolved ARPES intensity from the $Bi_2Se_3$ topological surface state (see section IIIB) at an electron energy of $E-E_F = 0.525$ eV (see Fig. 1E symbols). Fitting the data with a Gaussian convolution of an instantaneous rise at $t = 0$ ps followed by an exponential decay resulting in a FWHM of 475 ± 20 fs, which corresponds to a probe pulse duration of 460 ± 20 fs. We note that this value is smaller than the one reported by Pelia et al. (700 fs) [17] based on a similar design, but somewhat longer than that reported by Lee et al. (250 fs) [18] who used a more complex grating-based setup.

## III. RESULTS and DISCUSSION

In this section we present the results for the static ARPES characterization of the $Bi_2Se_3$ surface state (section IIIA) as well as the optically excited electron dynamics (sections B, C) using the setup described above. It is important to stress that we utilize the 2D-momentum detection capability of the ARTOF analyzer in IIIB and IIIC to simultaneously measure ARPES signals from the surface state at all 2D electron momenta within the detection window, thus enabling conclusions about the total surface-state electron population dynamics.

### A. Static momentum distribution curves (MDC)

The ARPES intensity, $I(E,t)$, at energy, $E$, momentum, k, and time, $t$, can be written as [14]

$$I(E,k,t) \propto |M(E,k,\hbar\omega)|^2 A(E,k,t)\, D(E,t)\, f(E,t) \tag{3}$$

Where $M(E,\hbar\omega)$ desrcribe the ARPES matrix elements, $A(E,k,t)$ is the single particle spectral function, $D(E,t)$, is the density of states and $f(E,t)$ is the electron distribution. In thermal equilibrium $f(E,t)$ reduces to the Fermi-Dirac distribution $f_{FD}(E) = \frac{1}{e^{(E-E_F)/k_BT}+1}$.

Figure 2A shows typical electron momentum distribution images at selected energies relative to the Fermi level, $E-E_F$. The photoelectron intensity was integrated over $\pm 50$ meV in Fig. 2A. The photoemission cross sections at 10.8 eV photon energy heavily favor transitions from the topological surface state, thus leading to a significantly higher surface state intensity when compared to bulk bands [44]. This can clearly be seen in Figs. 2B, C that show the band dispersions along the $\bar{\Gamma} - \bar{K}$ and $\bar{\Gamma} - \bar{M}$ surface directions, respectively. The main ARPES intensity is seen for the surface state while the bulk states appearing at smaller electron momenta possess significantly less intensity. The ARPES intensity distribution vs. electron momentum above the Dirac point (at $E-E_F$ = -350 meV) closely follows previous studies [24, 42, 44] taking into account that the intensity distribution within the surface state ( Fig. 2A) depends on the details of the photoemission process, such as the photon beam incidence direction and polarization, matrix elements, as well as the depth dependence of the surface state [45, 46].

Figures 2D and E show measured MDC slices along the $\bar{\Gamma} - \bar{K}$ and $\bar{\Gamma} - \bar{M}$ directions at the Fermi level (in black) compared to fitted Lorentzian peak profiles (in cyan) aimed at extracting their lifetime broadening following ref. [47]. We obtain values of $\Delta k = 0.030 \pm 0.010$ $Å^{-1}$ and $0.032 \pm 0.010$ $Å^{-1}$ for the MDC full width at half maximum along $\bar{\Gamma} - \bar{M}$ and $\bar{\Gamma} - \bar{K}$ directions, respectively. These values compare favorably with pervious measurements of surface state MDC widths for various materials [15, 16, 47]. In particular, we can compare the corresponding electronic self-energy lifetime broadening $Im(\Sigma) = \frac{1}{2}\frac{dE(k)}{dk}\Delta k$ to previous measurements on $Bi_2Se_3$ [47]. We obtain values for $Im(\Sigma)$ of $60 \pm 20$ meV and $64 \pm 20$ meV along $\bar{\Gamma} - \bar{M}$ and $\bar{\Gamma} - \bar{K}$, respectively. In ref. [47] it was noted that the observed surface state self-energy lifetime depended on the sample preparation (exfoliation) and varied between 34 meV and 69 meV at 250 K. We note that the good agreement in terms of momentum resolution clearly indicates a lack of space charge broadening in our measurements. It also indicates a similar energy resolution of our setup compared to value of 15 meV in ref. [47].

## B. Population dynamics for selected $E-E_F$ values

In the following we use the momentum-integrated ARPES intensity, $I(E,t)$, in Eq. (3) to gain access to the surface-state population dynamics. It has been shown that the temporal variation of the spectral function $A(E,t)$ leads to small momentum shifts of the surface state bands [40] which were assigned to electron-phonon coupling effects. The momentum integration employed here is insensitive to such effects. In addition, we ignore possible temporal changes of the ARPES matrix element effects and instead assign intensity changes above and below $E_F$ in Fig. 3 solely to state filling effects [26].

Upon optical excitation, some electronic states above the Fermi level become occupied and contribute to the photoemission intensity distribution. Figure 3A displays the equilibrium state (before time zero) photoemission intensities azimuthally averaged over all $k_{||}$ momentum directions. Figure 3B shows the intensity difference after optical excitation, integrated over a pump-probe time delay range of 10 ps, relative to the equilibrium case. It is evident from Fig. 2B that also above $E_F$ the intensity maxima follow closely the surface state momentum dispersion. This indicates that also above $E_F$ the azimuthally averaged spectra are not very sensitive to bulk-state contributions [44]. We find no evidence that additional surface resonances observed at higher $E-E_F$ values [24] significantly contribute to the total photoemission intensity. This enables us to use the photoemission intensity averaged over all measured electron momenta (see Fig. 2A) as a qualitative tool to characterize the surface state population dynamics for the remainder of this paper.

The 1.5 eV optical excitation does not populate the $Bi_2Se_3$ surface state directly. Instead, the observed surface state electron population is the result of a decay of hot electrons from higher energy bands, i.e. hot electrons lose some of their energy via electron-hole generation closer to $E_F$ [41]. Monitoring such electron-hole excitation processes would require trackimg the electron transfer dynamics directly by spectroscopically probing initial and final state populations. However, this has remained difficult so far using time-resolved ARPES due to the very different photoemission cross sections of the involved electronic states. In this section we utilize the sensitivity of 10.8 eV ARPES to quantitatively monitor the amount of surface state electron and hole populations and obtain a qualitative picture of the bulk-surface charge transfer dynamics.

Figure 3C shows the total ARPES intensity variation vs pump-probe time delay for the $E$-$E_F$ slices defined in Fig. 3A and Table 1. We quantified the relative rise and decay times by fitting the data with a phenomenological function of the form

$$I(t) = A \operatorname{erf}\left(2\sqrt{\ln(2)}\frac{t-t_{onset}}{\tau_{rise}}\right)\exp\left(-\frac{t-t_{onset}}{\tau_{decay}}\right) \text{ with } \operatorname{erf}(t) = \frac{2}{\sqrt{\pi}}\int_0^t e^{-x^2}\,dx \qquad (4).$$

The fit parameters are summarized in Table 1. We note that that the electron energy interval specified by region 6 is used in section II to determine the probe pulse duration setting $t_{onset}$ to zero. The fitted rise times, $\tau_{rise}$, as well as the $t_{onset}$ values are different for the energy intervals 1-6 (see Table 1). Specifically, $\tau_{rise}$ grows while moving from the highest to lowest energy hot-electron interval with a difference of ~0.2 ps, as seen in Table 1. Along with this, $t_{onset}$ takes a positive shift that delays further the time before the maximum population is reached. This indicates these two parameters are not independent of each other and are both influenced by the non-equilibrium electron dyanmics in a similar way. Qualitatively, this means that the highest positive $E$-$E_F$ states are populated fastest and it takes more than ~0.4 ps longer before states near $E_F$ reach their population maximum. The depletion of the states below $E_F$ reaches the maximum at nearly the same time as the highest occupation is reached on the high-energy slice (see Fig. 3). We point out that a detailed modeling of these effects requires a complex rate-equation treatment of the filling and depopulation of the different electronic levels that is beyond the scope of this paper.

The population decay dynamics at the highest $E-E_F$ values is well described by an exponential decay. For lower $E-E_F$ the decay slows down and starts to deviate from the exponential fit. In addition, the hole population vs. time does not display an exponential decay behavior. After the rapid rise it remains nearly constant up to ~4 ps and subsequently decays. Crepaldi et al. [43] modeled the population dynamics above $E_F$ as well by introducing a time dependent electron temperature in a Fermi-Dirac population of the surface state. However, a time-dependent temperature variation in a Fermi-Dirac-like surface state population does not describe the nearly flat hole population up to ~4 ps. This indicates that there are some key ingredients missing in the description of the electron-hole dynamics. One of them is a non-equilibrium electron-hole distribution which we will address in section IIIC. For the remainder of this section, we address the question of a possible charge exchange between bulk and surface states.

In Fig. 3D we display the total surface state population which is seen to initially increase by almost 30% up to ~1 ps. To our knowledge, such a huge change in population has not been reported before. It demonstrates that electrons from bulk states need to be transferred to the surface state via the laser-excited hot electron decay during this time. The decay of the surface state electron population on the ps time scale also does not follow an exponential behavior. The latter would be expected for electron-phonon induced energy dissipation [40, 42]. In fact, the surface state population starts to level off at ~6 ps and subsequently has a value comparable to before pumping. We therefore associate the deviation from a purely exponential surface state population decay to electronic back transfer to bulk states that are not probed in our experiment. The nealy equal surface state population before the pump and above ~6 ps will be used in the following section to determine the laser-induced temperature difference between these conditions that are characterized by a thermalized Fermi-Dirac distribution with identical chemical potentials (i.e. particle numbers).

## C. Surface state population thermalization

A non-equilibrium electron distribution following the absorption of a fs laser pulse is characterized by a deviation from the equilibrium Fermi-Dirac electron distribution [48]. In this section we follow this thermalization process for the topological surface state and provide evidence that thermalization is practically never achieved unless all laser-induced electron transfer processes (see section IIIB) have been reversed.

Photoemission spectroscopy offers the unique possibility to directly extract the electron population from energy distribution curves (EDC) and compare it to a Fermi-Dirac distribution [48]. Figure 4 shows measured momentum-integrated EDCs (see Fig. 3) at several pump-probe time delays (colored lines) compared to the ground-state EDC (gray line) before pumping. The EDCs in Fig. 4A represent the time-dependent surface state population above the Dirac point at -0.35 eV (see section IIIA). Note that below the Dirac point also bulk states contribute to the momentum-integrated EDC signal which explains the pronounced intensity asymmetry at $E-E_F$ values around the Dirac point leading to the sharp rise in signal at values of $E-E_F < -0.45$ eV.

The EDCs display the trend outlined in section IIIB where below $E_F$ we see a reduction (hole generation) while above $E_F$ additional surface state electrons are detected. For large delay times (>6 ps) the missing intensity below $E_F$ is roughly the same as the gain above $E_F$, i.e. electron and holes above and below $E_F$, respectively, are about equal. Naturally this is in agreement with the quantitative evaluation in Fig. 3.

However, at 0.6 ps, corresponding to the maximum surface state population (see Fig. 3B), there are clearly more additional electrons above $E_F$ than missing ones below $E_F$, i.e. the electron and hole distribution is unequal. This corresponds to the bulk-surface charge transfer described in the previous section. Fig. 4B shows that the transferred electrons reside in states with $E-E_F$ up to the highest measured value (0.6 eV) with a clearly visible “kink” around $E-E_F$. This “kink” seems to move to lower $E-E_F$ values up to ~6 ps. Afterwards it is no longer discernible and the distribution is approximately linear above $E_F$ in the log-plot of Fig. 4B.

According to Eq. (3) the “kink” feature in Fig. 4B could be caused by a time dependance of either $A(E,t)$, $D(E,t)$ or $f(E,t)$ in Eq. (3). However, as discussed above, it is more likely that $f(E,t)$ displays the pronounced time dependence required to explain these results. We, therefore, consider it a fingerprint of a non-equilibrium electron distribution between 0 and 6 ps. In the following we show how to describe the measurement <0ps and >6ps via equilibrium Fermi-Dirac distributions, $f_{FD}(E,t)$ even if the density-of-states is not accurately known.

Figure 4C demonstrates that before time-zero and after ~6 ps $f(E,t)$ can be described by a Fermi-Dirac distribution, implying that for times in-between this is not the case. For time-independent $S(E,t)$ and $D(E,t)$ in Eq. (3) we can quantitatively compare the ratio of $f(E,-2\,ps)\,/\,f(E,9\,ps)$ to the measurements. This results in good agreement for $T_{-2ps} = 300$ K, i.e. room temperature before arrival of the optical pump, and $T_{9ps} = 395$ K. The temperature increase of $\Delta T = 95$ K corresponds to $k_BT \sim 10$ meV. Although this is comparable to the room-temperature thermal broadening, our experimental resolution of 10-20 meV (see section II) enables unambiguous access to such small temerature changes.

## IV. SUMMARY AND CONCLUSIONS

In this work we used a novel 10.8 eV time- and angle-resolved photoemission spectroscopy setup to study the population dynamics within the $Bi_2Se_3$ topological surface state. We demonstrated that 1.5 eV optical excitation leads to a significant electron transfer during the first 0.6 ps from bulk states into the topological surface state. This leads to a non-equilibrium surface state population that deviates from the equilibrium Fermi-Dirac distribution. This non-equilibrium scenario persists during the subsequent ps energy relaxation processes until around 6 ps, when the original surface state population is re-established.

## ACKNOWLEDGMENTS

HAD acknowledges support by the Knut and Alice Wallenberg Foundation (grant 2022.0108) and the Swedish Research Council (grant 2022-02881).

## AUTHOR DECLARATIONS

Conflict of Interest: The authors have no conflicts to disclose.

## DATA AVAILABILITY

The data that support the findings of this study are available from the corresponding author.

# FIGURES and CAPTIONS

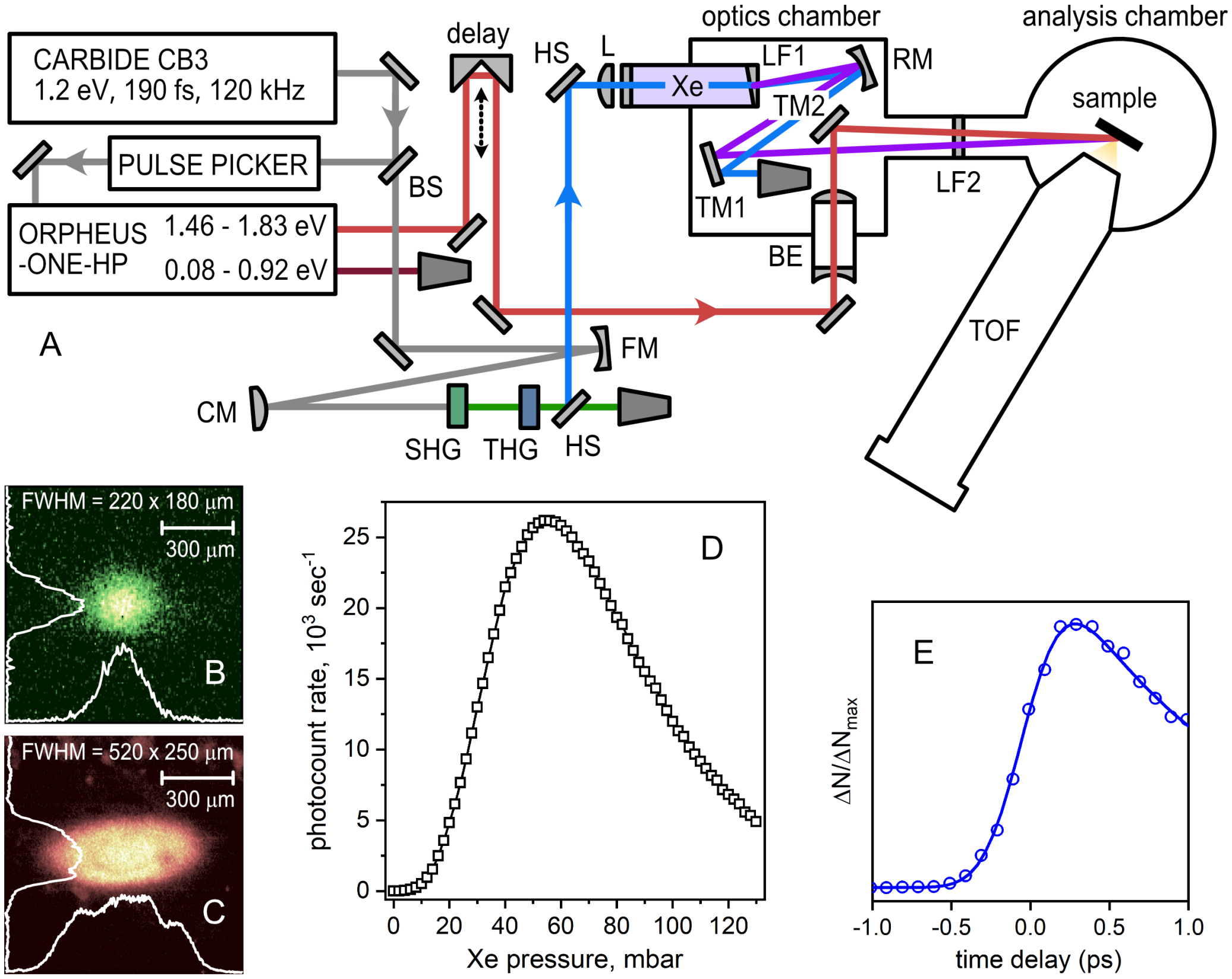

**Fig. 1. ARPES setup**. **(A)** Principle optical scheme: BS is the beam splitter @ 1030 nm; FM and CM are the focusing and collimating mirrors of the reflective telescope; SHG and THG are the second and third harmonics generators on the BBO crystals, respectively; HS is the harmonics seperator; L is the 125 mm focal length positive lens; LF1 and LF2 are is the lithium fluoride windows, the LF1 window possesses the $5^0$ optical wedge; RM is the refocusing spherical mirror with the -0.5 m radius of curvature; TM1 and TM2 are the tuning mirrors; BE is the focusing beam expander; TOF is the Angle-Resolved Time-of-Flight spectrometer (ARTOF 2, Scienta Omicron AB); **(B, C)** are light intensity distributions on the Ce:YAG crystal plate located at the sample plane when it is illuminated by the probe and pump beams, respectively; **(D)** are the 9th harmonics pulse energies and photoelectron count rate as the functions on Xe gas pressure which are measured at different pulse energies of the 3rd harmonics. (**E**) ARPES intensity at $E-E_F$ = 0.6eV vs pump-probe time delay.

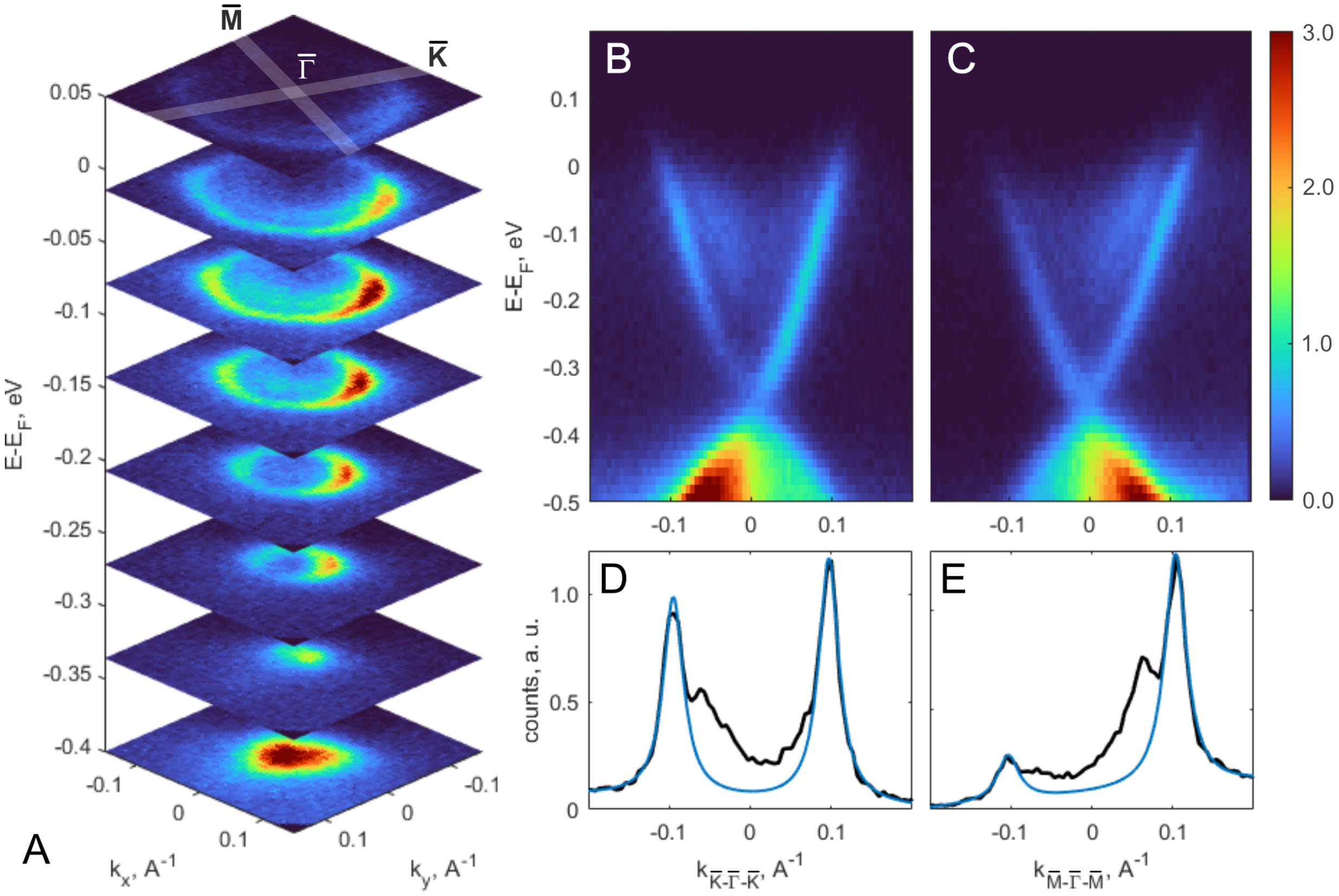

**Fig. 2. Surface state dispersion in $Bi_2Se_3$**. (**A**) Electron $k_x$-$k_y$ momentum distributions vs. electron energy relative to the Fermi level, E-$E_F$. The width of the individual energy slices is 100 meV. (**B, C**) band dispersions along the $\bar{K}$-$\bar{\Gamma}$-$\bar{K}$ and $\bar{M}$-$\bar{\Gamma}$-$\bar{M}$ directions, respectively, as indicated in (**A**). (**D, E**) corresponding number density profiles of the electron photocounts integrated over $E_F$ ± 25 meV. Experimental data are given in black, the least-squared numerical fits with double Lorentzian are given in cyan.

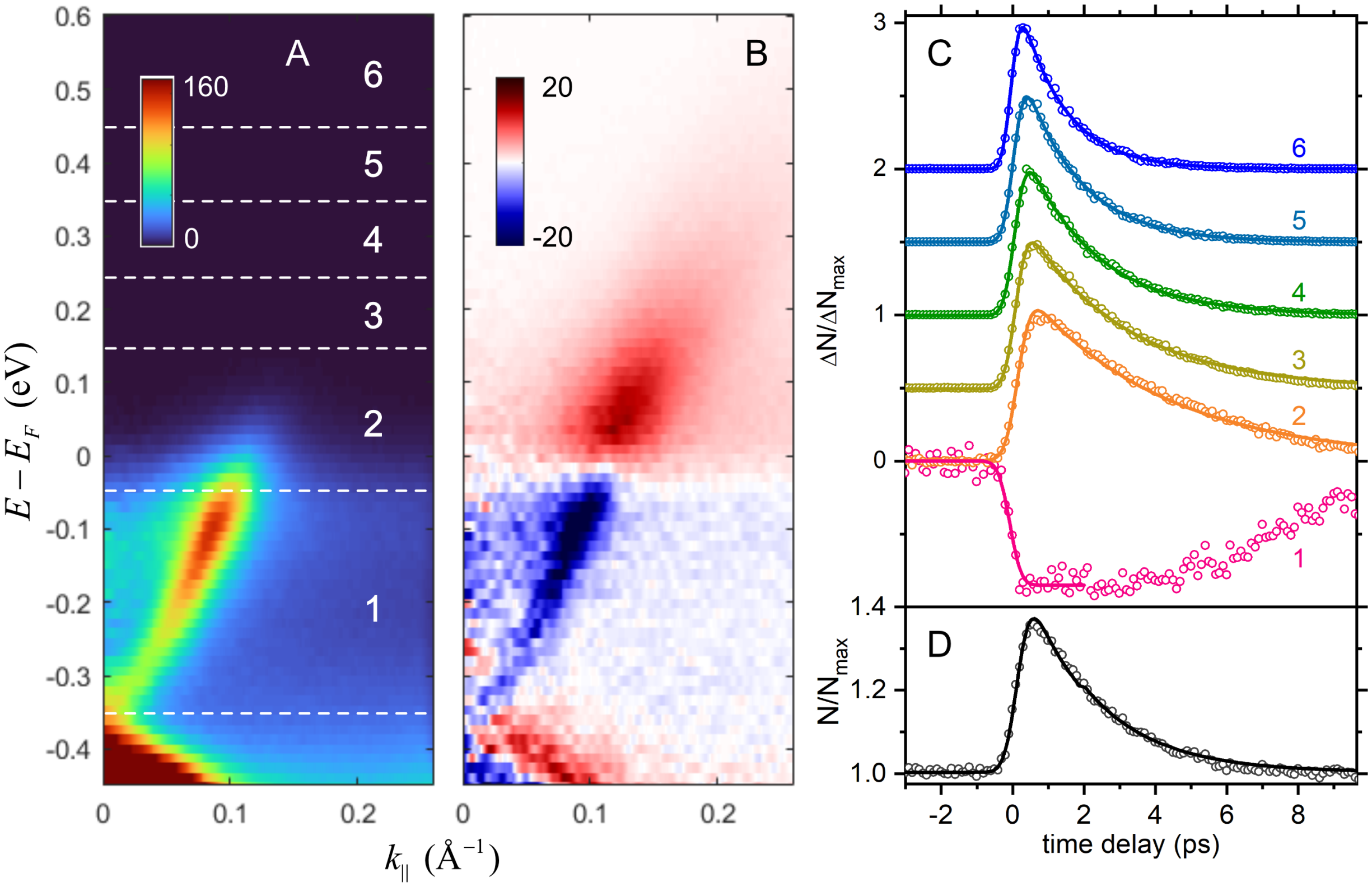

**Fig. 3. Surface state dynamics and charge transfer**. (**A**) Azimuthally integrated in-plane electron momentum distributions vs. $E-E_F$ values given for negative pump-probe time delays (the equilibrium state). (**B**) Averaged from -0.6 ps to +9.6 ps time delay for the in-plane momentum distribution with respect to the equilibrium state. (**C**) Relative changes in the electron photocounts vs. time delay for different energy intervals, as indicated in (**A**). (**D**) Electron photocounts vs. time delay integrated over all energy intervals 1-6.

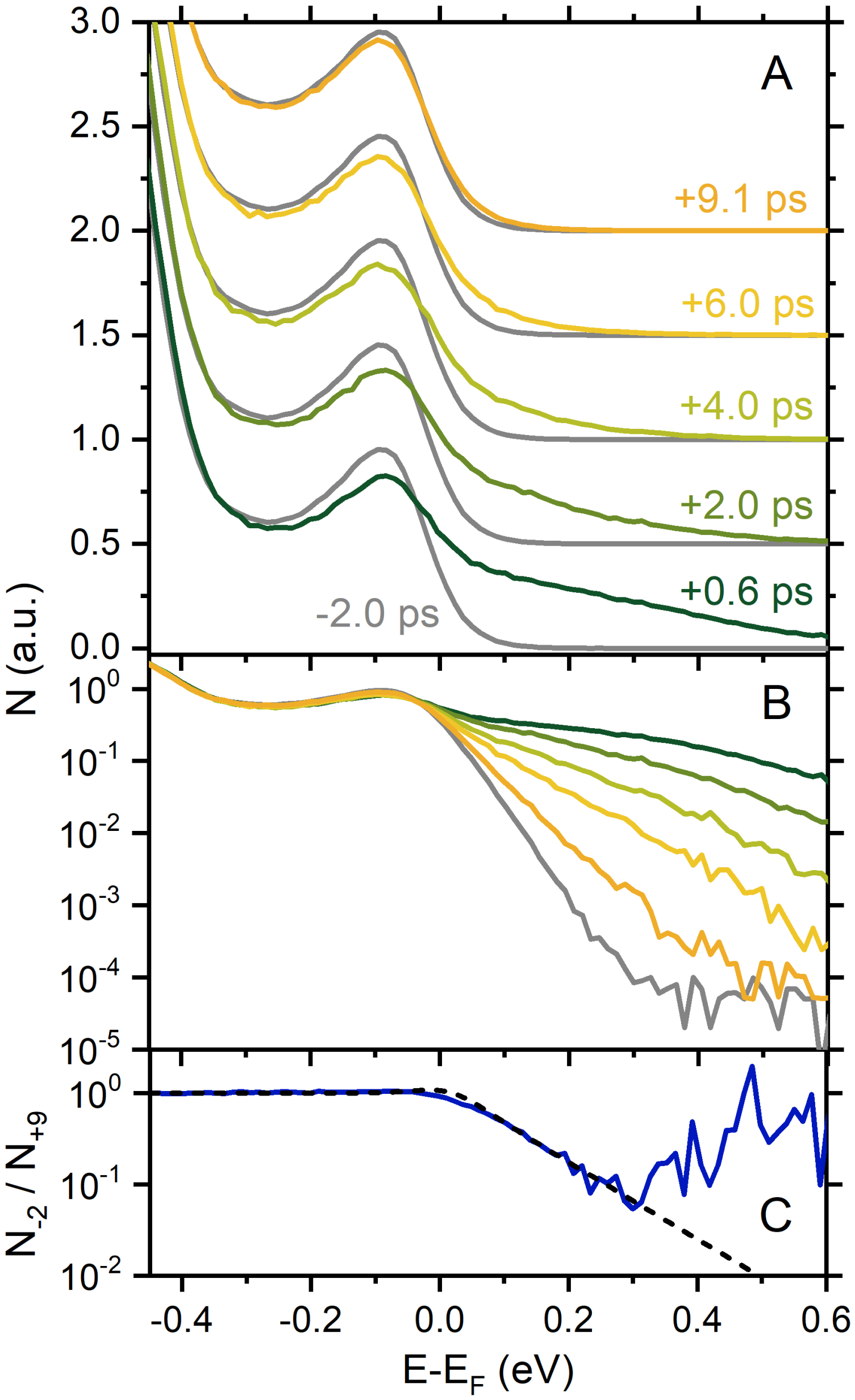

**Fig. 4. Energy distribution curves (EDC) for various time delays. (A**) EDCs for the indicated time delays with the time bins equal to ±0.2 ps for all the delay times except for the -2.0 ps and +9.1 ps delays where the time bins are set to ±1.0 ps and ±0.5 ps, respectively. (**B**) Log-plot of the EDCs in (**A**). (**C**) EDC intensity ratio at -2 and 9 ps. The dashed line is the ratio of two Fermi-Dirac distributions at 300 K and 395 K.

# TABLES and CAPTIONS

| Region | 1 | 2 | 3 | 4 | 5 | 6 | 1 - 6 |
|---|---|---|---|---|---|---|---|
| $E - E_F$, eV | -0.20±0.15 | 0.05±0.10 | 0.2±0.05 | 0.30±0.05 | 0.40±0.05 | 0.53±0.08 | 0.13±0.48 |
| $\tau_{rise}$ (ps) | 0.64±0.07 | 0.68±0.03 | 0.60±0.02 | 0.58±0.02 | 0.55±0.02 | 0.47±0.02 | 0.67±0.03 |
| $\tau_{decay}$ (ps) | ∞ | 3.91±0.09 | 2.81±0.05 | 2.00±0.04 | 1.57±0.03 | 1.24±0.03 | 1.96±0.07 |
| $\tau_{onset}$ (ps) | 0.12±0.07 | 0.17±0.03 | 0.11±0.02 | 0.10±0.02 | 0.07±0.01 | 0.00±0.01 | 0.18±0.02 |
| A | 356±17 | 3010±44 | 1660±32 | 1170±25 | 677±21 | 476±17 | 5720±122 |

**Table 1. Summary of the fit parameters** using Eq. (4) for the data shown in Fig. 2C as described in the text. The energy regions 1-6 are given as the mean energy ± energy bin half widths.